\documentclass[journal,draftcls, onecolumn]{IEEEtran}
\usepackage[dvipdfmx]{graphicx}
\usepackage{amsmath}
\usepackage{amssymb}
\usepackage{amsfonts}
\usepackage{mathrsfs}
\usepackage{theorem}
\usepackage{color}
\usepackage{tikz-cd}
\DeclareMathAlphabet{\bm}{OML}{cmm}{b}{it}
\theorembodyfont{\rmfamily}
\newtheorem{theorem}{Theorem}
\newtheorem{lemma}{Lemma}
\newtheorem{definition}{Definition}
\newtheorem{corollary}{Corollary}

\newtheorem{proposition}{Proposition}

\newcommand{\qed}{\hfill \IEEEQED}

\newcommand{\bol}[1]{\mathbf{#1}}
\newcommand{\rom}[1]{\mathrm{#1}}
\newcommand{\san}[1]{\mathsf{#1}}

\renewcommand{\theenumi}{(\roman{enumi})}

\begin{document}

\title{Local Incompatibility of Entropy Rates for Hidden Markov Models under Embeddings}

\author{Shun Watanabe\thanks{The author is with the Department of Electrical Engineering and Computer Science, Tokyo University of Agriculture and Technology, Tokyo 184-8588, Japan, (e-mail: shunwata@cc.tuat.ac.jp).}}


\maketitle
\begin{abstract}
It is well known that the entropy rate of a Markov chain admits a single-letter characterization. In contrast, although explicit series representations are known for certain special cases of hidden Markov models (HMMs), no general compact formula is known. 
In this paper, we introduce a local compatibility condition under embeddings into higher-order Markov chains as an approach to ruling out characterizations with certain desirable properties without restricting attention to any particular algebraic form of representation.
To motivate this condition, we show that the single-letter characterization of the entropy rate of an ordinary Markov chain satisfies local compatibility. On the other hand, we demonstrate the existence of HMMs whose entropy rates violate this condition. 
More specifically, for every $m\ge 2$, we construct an $m$th-order perturbation of a binary first-order Markov chain that preserves the distribution of every block of $m$ consecutive symbols but changes the entropy rate of the output of a binary erasure channel to first order.
This implies that their entropy rates admit no characterization satisfying local compatibility under higher-order embeddings.
\end{abstract}

\section{Introduction} \label{section:introduction}

One of the central objectives of information theory is to characterize the fundamental limits of operationally defined coding problems in terms of compact and tractable information-theoretic quantities. For instance, the fundamental limit of lossless compression for independent and identically distributed (i.i.d.) sources is characterized by Shannon entropy. More generally, the fundamental limit of lossless compression for stationary ergodic sources is characterized by the entropy rate \cite{cover}.
However, the definition of the entropy rate itself involves a limiting operation and thus does not directly yield a closed-form expression. For Markov chains, arguably the most basic model of sources with memory, the entropy rate can be expressed as the conditional entropy involving two consecutive time instances, yielding what is commonly referred to as a single-letter characterization. In contrast, for hidden Markov models (HMMs), in which a Markov chain is observed through a function or a channel, numerical approximation methods \cite{Bir:62} and explicit series representations for certain special cases \cite{LiHan:18} are known, but no general compact characterization 
is known \cite{EphMer:02}. 
In fact, Blackwell \cite{Bla:57} derived an exact integral representation of the entropy rate of HMMs and suggested that the entropy rate might be an intrinsically complicated function of the transition matrix and the observation function.
Also, even for jointly Markov sources, no general compact formula for the conditional entropy rate is known 
when the conditioning source is a hidden Markov process \cite{HayWat:20}.

Even though the main topic of this paper is the entropy rates for HMMs,
the motivation for this work extends beyond the study of HMMs.
In information theory, particularly in network information theory, obtaining single-letter characterizations of the fundamental limits of coding problems has long been recognized as an important research objective, and the pursuit of such characterizations has become an established research paradigm \cite{csiszar-korner:11,elgamal-kim-book}. 
Nevertheless, while we can often recognize a single-letter characterization when presented with a concrete example, there is no universally accepted definition of what we mean by a single-letter characterization \cite{Korner:87}. 
Several attempts have been made to formalize the notion of single-letter characterization 
by imposing mathematical restrictions on admissible forms of representation \cite{Agarwal:18,Li:23}.
Non-existence of certain types of characterizations has also been investigated from the viewpoint of computability \cite{BocSchPoo:20,GriBocSchPoo:24}.
Recently, Salek and Smith established a single-letter characterization of the capacity region of the general broadcast 
channel involving a fixed number of auxiliary random variables \cite[Theorem 1]{SalSmi:26}. 
However, the cardinalities of the auxiliary random variables in their characterization 
cannot be bounded in terms of the channel alphabet sizes alone in general.

In this paper, rather than imposing restrictions on the form of a characterization, 
we propose an approach for ruling out characterizations with certain desirable properties by examining the intrinsic properties of the function of interest.
Specifically, we focus on the local behavior of the quantity of interest under embeddings into higher-order models. From this perspective, we introduce the notion of local compatibility under higher-order embeddings; roughly speaking, local compatibility means that, when a source is embedded into a higher-order model, perturbations that preserve the lower-order joint distribution induce no first-order change in the quantity of interest. 
We show that the entropy rate of Markov chains satisfies the local compatibility, whereas that of HMMs may fail to do so. 
Our example is constructed by perturbing a first-order Markov source observed through a binary erasure channel, for which the entropy rate admits an explicit series representation obtained by Li and Han in \cite{LiHan:18}.

Consequently,
there exists no characterization of the entropy rate of HMMs that is both locally compatible and faithful to the underlying higher-order models.
Although this result itself does not rule out the existence of a single-letter characterization of the entropy rate of HMMs, 
the lack of local compatibility can be viewed as a structural obstruction to obtaining a compact and tractable characterization.

In concurrent work,\footnote{Note that the two works take complementary perspectives.
Whereas \cite{SalSmi:26} seeks a compact characterization of the entropy rate of HMMs, 
the present paper seeks to rule out characterizations that satisfy certain structural properties.} 
Salek and Smith \cite[Theorem 2]{SalSmi:26} established a variational characterization of the entropy rate of hidden Markov processes 
using auxiliary random variables. Although explicit cardinality bounds are provided for approximation to arbitrary accuracy, 
it is not established whether the supremum or infimum can always be attained with finite auxiliary alphabets.

While this manuscript was being finalized, a related preprint by Mergen \cite{mergen2026-hidden-markov-transcendence} appeared. For a binary symmetric Markov chain observed through a binary symmetric channel, Mergen established the differential transcendence of the entropy rate, thereby ruling out a broad class of closed-form expressions.
The approach taken in the present paper differs from that of Mergen in that we investigate the local behavior of entropy rates under embeddings without specifying a class of candidate expressions.


\section{Markov Embedding and Local Compatibility}

\subsection{Transition matrix and edge measure}

Throughout this paper, we assume that ${\cal X}$ is a finite alphabet. 
All logarithms are to base two unless otherwise specified, and $h(\cdot)$ denotes the binary entropy function.
For integers $0 \le i \le j$, we use the shorthand notation $x_i^j := (x_i,\ldots,x_j)$. In particular, $x_0^m$ denotes a sequence of length $m+1$, and $x_1^m$ denotes the subsequence obtained by removing its first symbol. For a real-valued array $v$ indexed by a finite set $\mathcal A$, we define the $\ell_1$-norm as 
$\|v\|_1 := \sum_{a\in\mathcal A}|v(a)|$. In particular, $\|p-q\|_1$ denotes the $\ell_1$-distance between two probability distributions $p$ and $q$ on $\mathcal A$.

For a positive integer $m$, let $K(x_m|x_0^{m-1})$ be the probability of transition from state $x_0^{m-1} \in {\cal X}^m$
to state $x_m \in {\cal X}$. 
The transition matrix $K$ induces a Markov chain of order $m$.
Let ${\cal K}_m$ be the set of all transition matrices $K$ such that $K(x_m|x_0^{m-1})>0$ for every
$x_0^{m-1} \in {\cal X}^m$ and $x_m \in {\cal X}$; in this paper,
we restrict our attention to transition matrices in ${\cal K}_m$. 

For a given transition matrix $K \in {\cal K}_m$, 
since the induced Markov chain on ${\cal X}^m$ is irreducible, it has a unique
stationary distribution $\mu$ on ${\cal X}^m$ satisfying
\begin{align} \label{eq:stationarity}
\sum_{x_0} \mu(x_0^{m-1}) K(x_m|x_0^{m-1}) = \mu(x_1^m).
\end{align}
Then, we can define the edge measure 
\begin{align}
q(x_0^m) = \mu(x_0^{m-1}) K(x_m|x_0^{m-1}).
\end{align}
From \eqref{eq:stationarity}, the edge measure satisfies the stationarity condition, 
\begin{align} \label{eq:edge-stationarity}
\sum_{\tilde{x}} q(\tilde{x}, x_1^m) = \sum_{\tilde{x}} q(x_1^m,\tilde{x}).
\end{align}
Thus, the $m$-block marginal $q^{[m]}$ of the edge measure $q$ is well defined.

Let ${\cal M}_m$ be the set of all distributions $q$ on ${\cal X}^{m+1}$ such that
$q(x_0^m)>0$ for every $x_0^m \in {\cal X}^{m+1}$ and \eqref{eq:edge-stationarity} is satisfied. 
Then, we can obtain a transition matrix $K_q \in {\cal K}_m$ by
\begin{align}
K_q(x_m|x_0^{m-1}) := \frac{q(x_0^m)}{q^{[m]}(x_0^{m-1})}.
\end{align}
In this manner, there is a one-to-one correspondence between ${\cal K}_m$ and ${\cal M}_m$. 

The sets ${\cal K}_m$ and ${\cal M}_m$ can be regarded as $|{\cal X}|^m(|{\cal X}|-1)$-dimensional manifolds.
In information geometry, we often focus on ${\cal K}_m$, and ${\cal M}_m$ is regarded as a mixture representation of ${\cal K}_m$;
see \cite{Nagaoka:05, WolWat:23} for more detail. For the purpose of this paper, it is more convenient to work with edge measures, and we focus on ${\cal M}_m$.

To study the local behavior of a function at $q \in {\cal M}_m$, we perturb $q$ along straight lines.
We define the tangent space $T_q{\cal M}_m$ to be the set of arrays $v \in \mathbb{R}^{{\cal X}^{m+1}}$ for which
$q+t v \in {\cal M}_m$ for all sufficiently small $|t|$. Since $q$ is strictly positive, this gives
the tangent space of ${\cal M}_m$, i.e.,
\begin{align} \label{eq:tangent-space}
T_q{\cal M}_m := \bigg\{ v \in \mathbb{R}^{{\cal X}^{m+1}}: \sum_{x_0^m} v(x_0^m) = 0,~\sum_{\tilde{x}} v(\tilde{x},x_1^m) = \sum_{\tilde{x}} v(x_1^m,\tilde{x})~\forall x_1^m \in {\cal X}^m \bigg\}.
\end{align}
Equivalently, these are precisely the velocities at $q$ of smooth curves in ${\cal M}_m$.
In the terminology of information geometry, it corresponds to the mixture representation of a tangent space.
Note that the right-hand side of \eqref{eq:tangent-space} is independent of $q$ since the normalization and stationarity constraints 
are affine. This representation of tangent vectors is consistent with the mixture structure of ${\cal M}_m$.

A function $F_m:{\cal M}_m \to \mathbb{R}$ is differentiable at $q\in {\cal M}_m$ if there exists a linear mapping (differential)
\begin{align}
\rom{D}F_m(q): T_{q}{\cal M}_m \to \mathbb{R}
\end{align}
such that
\begin{align}
F_m(q+v) = F_m(q) + \rom{D}F_m(q)[v] + o(\|v\|_1),~~~(v \to 0,~v \in T_{q}{\cal M}_m).
\end{align}
For a fixed $v \in T_q{\cal M}_m$, it provides a directional derivative
\begin{align}
\rom{D}F_m(q)[v] = \frac{d}{dt} F_m(q+tv)\bigg|_{t=0}.
\end{align}

\subsection{Markov Embedding and Projection}

For $1 \le r < m$, we define the projection operator $\pi_{m\to r}:{\cal M}_m \to {\cal M}_r$ by
\begin{align} \label{eq:definition-projection}
\pi_{m\to r}(q)(x_0^r) := \sum_{\tilde{x}^{m-r}} q(\tilde{x}^{m-r},x_0^r)
\end{align}
for $q \in {\cal M}_m$; from \eqref{eq:edge-stationarity}, it can be verified that
\begin{align}
\sum_{\tilde{x}} \pi_{m\to r}(q)(\tilde{x},x_1^r) = \sum_{\tilde{x}} \pi_{m\to r}(q)(x_1^r,\tilde{x}),
\end{align}
and thus $\pi_{m\to r}(q) \in {\cal M}_r$. 

Conversely, 
for a given edge measure $p \in {\cal M}_r$, we define the embedding $\iota_{r\to m}(p)$ of $p$ into ${\cal M}_m$ by
\begin{align}
\iota_{r\to m}(p)(x_0^m) := p(x_0^r) \prod_{t=r+1}^m K_p(x_t |x_{t-r}^{t-1}),
\end{align}
where $K_p$ is the transition matrix induced by $p$. This correspondence is
equivalent to $K_p \mapsto K_{\iota_{r\to m}(p)}$, which is known as the Hudson expansion \cite{WolWat:24}.

The projection and the embedding satisfy
\begin{align} \label{eq:composition-pi-iota}
\pi_{m\to r} \circ \iota_{r \to m} = \mathrm{id}_{{\cal M}_r}.
\end{align}

The projection $p=\pi_{m\to r}(q)$ induces the linear mapping (differential) 
$\rom{D}\pi_{m\to r}(q): T_q{\cal M}_m \to T_p{\cal M}_r$.
Since marginalization is linear, its differential acts on a perturbation by the same summation as in \eqref{eq:definition-projection},
and it is given by
\begin{align} \label{eq:differential-pi}
\rom{D}\pi_{m\to r}(q)[v](x_0^r) = \sum_{\tilde{x}^{m-r}} v(\tilde{x}^{m-r},x_0^r).
\end{align}
In fact, for $w=\rom{D}\pi_{m\to r}(q)[v]$ and a differentiable function $F_r$, it holds that
\begin{align}
\frac{d}{dt} (F_r\circ \pi_{m\to r})(q+tv)\bigg|_{t=0} = \frac{d}{dt} F_r(p+tw) \bigg|_{t=0}.
\end{align}

\subsection{Local Compatibility}

We are ready to define the central notions of this paper.
\begin{definition}[Compatibility]
For $1\le r < m$, we say that the function $F_m:{\cal M}_m \to \mathbb{R}$ is compatible with $F_r:{\cal M}_r \to \mathbb{R}$
under embedding $\iota_{r\to m}$ if the following relation holds:
\begin{align}
F_r = F_m \circ \iota_{r\to m}.
\end{align}
\end{definition}

\begin{definition}[Local compatibility] \label{definition:local-compatible}
For $1\le r < m$, suppose that $F_m:{\cal M}_m \to \mathbb{R}$ is  compatible with $F_r:{\cal M}_r \to \mathbb{R}$
under embedding $\iota_{r\to m}$. For a given $p_0 \in {\cal M}_r$, let $q_0 = \iota_{r\to m}(p_0)$. 
We say that $F_m$ is locally compatible with $F_r$ at $q_0$ if\footnote{The condition \eqref{eq:local-compatibility} means that,
for every $\varepsilon>0$, there exists $\delta>0$ such that
\begin{align}
\frac{|F_m(q) - F_r(\pi_{m\to r}(q))|}{\|q-q_0\|_1} \le \varepsilon 
\end{align}
for every $q \in {\cal M}_m$ satisfying $0<\|q-q_0\|_1\le \delta$.}
\begin{align} \label{eq:local-compatibility}
F_m(q) - F_r(\pi_{m\to r}(q)) = o(\|q-q_0\|_1),~~~(q \to q_0, ~q\in {\cal M}_m).
\end{align}
\end{definition}

\begin{proposition} \label{proposition:local-compatibility}
For $1\le r < m$, let $F_m:{\cal M}_m \to \mathbb{R}$ be compatible with $F_r:{\cal M}_r \to \mathbb{R}$
under embedding $\iota_{r\to m}$. If $F_m$ is differentiable at $q_0 = \iota_{r\to m}(p_0)$ for a given $p_0$, 
then the following three conditions are equivalent:
\begin{enumerate}
\item \label{condition:local-compatibility-1} The function $F_m$ is locally compatible with $F_r$
at $q_0$ in the sense of Definition \ref{definition:local-compatible}

\item \label{condition:local-compatibility-2} For the differentials $\rom{D}F_m(q_0)$, $\rom{D}F_r(p_0)$, $\rom{D}\pi_{m\to r}(q_0)$, 
the following relation holds:
\begin{align}
\rom{D}F_m(q_0) = \rom{D}F_r(p_0) \circ \rom{D}\pi_{m\to r}(q_0).
\end{align}

\item \label{condition:local-compatibility-3} For every $v\in \rom{ker}\rom{D}\pi_{m\to r}(q_0)$,
\begin{align}
\rom{D}F_m(q_0)[v] = 0.
\end{align}
\end{enumerate}
\end{proposition}
\begin{proof}
Since $F_r = F_m \circ \iota_{r\to m}$ and $\iota_{r \to m}$ is smooth, $F_r$ is differentiable at $p_0$.
Then, the Taylor approximation gives
\begin{align}
F_m(q_0 + v) - F_r\circ \pi_{m\to r}(q_0+v)
&= \rom{D}F_m(q_0)[v] - ( \rom{D}F_r(p_0) \circ \rom{D}\pi_{m\to r}(q_0))[v] + o(\|v\|_1). \label{eq:Taylor-approximation}
\end{align}
Since Condition \ref{condition:local-compatibility-1} can be written as
\begin{align}
F_m(q_0+v) - F_r(\pi_{m\to r}(q_0+v)) = o(\|v\|_1),~~~(v\to 0,~v \in T_{q_0}{\cal M}_m),
\end{align}
Condition \ref{condition:local-compatibility-1} and Condition \ref{condition:local-compatibility-2} are equivalent. 

Since $(\rom{D}F_r(p_0) \circ\rom{D}\pi_{m\to r}(q_0))[v]=0$ for $v \in \rom{ker}\rom{D}\pi_{m\to r}(q_0)$, Condition \ref{condition:local-compatibility-2}
implies Condition \ref{condition:local-compatibility-3}.

In order to prove that Condition \ref{condition:local-compatibility-3} implies Condition \ref{condition:local-compatibility-2}, let us denote 
$A = \rom{D}\iota_{r\to m}(p_0)$ and $B = \rom{D}\pi_{m\to r}(q_0)$. By taking the derivative of \eqref{eq:composition-pi-iota}, we have
$B A = \rom{id}_{T_{p_0}{\cal M}_r}$. Thus, for any $v \in T_{q_0}{\cal M}_m$, we have
\begin{align}
B(v - ABv) = Bv - BABv = 0,
\end{align}
i.e., $v - ABv \in \rom{ker}B$. On the other hand, by taking the derivative of
the compatibility condition $F_m\circ \iota_{r\to m}=F_r$, we have
\begin{align} 
\rom{D}F_m(q_0) \circ A = \rom{D}F_r(p_0).
\end{align}
Thus, Condition \ref{condition:local-compatibility-3} implies Condition \ref{condition:local-compatibility-2} as follows:
\begin{align}
\rom{D}F_m(q_0)[v] &= \rom{D}F_m(q_0)[ABv] \\
&= (\rom{D}F_m(q_0) \circ A)[Bv] \\
&= \rom{D}F_r(p_0)[Bv] \\
&=(\rom{D}F_r(p_0)\circ B)[v],
\end{align}
where the first identity follows from Condition \ref{condition:local-compatibility-3} and $v - ABv \in \rom{ker}B$.
\end{proof}

\section{Local Compatibility of Entropy Rates for Markov Chains}

In this section, we show that the entropy rate of a Markov chain satisfies the local compatibility.
For a given $q \in {\cal M}_m$, let $\bm{X}=\{X_i\}_{i=0}^\infty$ be the stationary Markov chain
induced by the transition matrix $K_q$, i.e.,
\begin{align}
\Pr( X_t = x_t \mid X_0^{t-1} = x_0^{t-1}) = K_q(x_t | x_{t-m}^{t-1})
\end{align}
for $t\ge m$ and 
\begin{align}
\Pr( X_0^{m-1} = x_0^{m-1}) = \mu(x_0^{m-1})
\end{align}
for the stationary distribution $\mu$ of $K_q$.
Let
\begin{align}
\mathscr{H}_m(q) := H(X_m|X_0^{m-1}) = \sum_{x_0^m \in {\cal X}^{m+1}} q(x_0^m) \log \frac{1}{K_q(x_m|x_0^{m-1})}
\end{align}
be the entropy rate function of $q$.
It is well known that the entropy rate of the Markov chain $\bm{X}$ is characterized as
\begin{align}
H(\bm{X}) := \lim_{n\to\infty} \frac{1}{n} H(X_1^n) = \mathscr{H}_m(q).
\end{align}

Obviously, $\mathscr{H}_m$ is compatible with $\mathscr{H}_r$ for $1\le r < m$. In fact, the following local
compatibility holds as well.

\begin{theorem}
For $1 \le r < m$ and any $p_0 \in {\cal M}_r$, the entropy rate function $\mathscr{H}_m$
is locally compatible with $\mathscr{H}_r$ at $q_0 = \iota_{r \to m}(p_0)$.
\end{theorem}
\begin{proof}
We provide two proofs. In the first proof, we directly verify Definition \ref{definition:local-compatible}.
Since the projection $\pi_{m\to r}(q)$ is the marginalization to the last $r+1$ coordinates, we have
\begin{align}
\mathscr{H}_r(\pi_{m\to r}(q)) = H(X_m|X_{m-r}^{m-1}).
\end{align}
Thus, 
\begin{align} \label{eq:proof-Markov-local-compatibility-1}
\mathscr{H}_r(\pi_{m\to r}(q)) - \mathscr{H}_m(q) = H(X_m|X_{m-r}^{m-1}) - H(X_m | X_0^{m-1}) = I(X_m \wedge X_0^{m-r-1}|X_{m-r}^{m-1}).
\end{align}
Furthermore, by noting that $X_0^{m-r-1}$, $X_{m-r}^{m-1}$, and $X_m$ form a Markov chain under $q_0$ and 
by using the Topsoe identity, we have
\begin{align}  \label{eq:proof-Markov-local-compatibility-2}
I(X_m \wedge X_0^{m-r-1}|X_{m-r}^{m-1}) \le D(q \| q_0).
\end{align}
By using the relation between the KL-divergence and the chi-square divergence, we have
\begin{align}  \label{eq:proof-Markov-local-compatibility-3}
D(q \| q_0) \le \frac{1}{q_{0,*} \ln 2} \|q-q_0\|_1^2,
\end{align}
where $q_{0,*} = \min_{x_0^m} q_0(x_0^m)>0$. By combining \eqref{eq:proof-Markov-local-compatibility-1},
\eqref{eq:proof-Markov-local-compatibility-2} and \eqref{eq:proof-Markov-local-compatibility-3},
we have  the condition in Definition \ref{definition:local-compatible}.

In the second proof, for any $v \in T_q{\cal M}_m$, by denoting $v^{[m]}(x_0^{m-1}) = \sum_{x_m} v(x_0^m)$ and 
$q_t=q+tv$, we have
\begin{align}
\rom{D}\mathscr{H}_m(q)[v] &= 
\frac{d}{dt}\{ H(q_t) - H(q_t^{[m]}) \} \bigg|_{t=0} \\
&= \sum_{x_0^m} v(x_0^m) \log \frac{1}{q(x_0^m)} - \sum_{x_0^{m-1}} v^{[m]}(x_0^{m-1}) \log \frac{1}{q^{[m]}(x_0^{m-1})} \\ 
&= \sum_{x_0^m} v(x_0^m) \log \frac{1}{K_q(x_m|x_0^{m-1})}.
\end{align}
Since $K_{q_0}(x_m|x_0^{m-1}) = K_{p_0}(x_m|x_{m-r}^{m-1})$ at $q_0=\iota_{r\to m}(p_0)$, by
noting that $w = \rom{D}\pi_{m\to r}(q_0)[v]$ is given by \eqref{eq:differential-pi}, we have
\begin{align}
\rom{D}\mathscr{H}_m(q_0)[v] &=  \sum_{x_{m-r}^m} w(x_{m-r}^m) \log \frac{1}{K_{p_0}(x_m|x_{m-r}^{m-1})} \\
&= (\rom{D}\mathscr{H}_r(p_0) \circ \rom{D}\pi_{m\to r}(q_0))[v].
\end{align}
Thus, Condition \ref{condition:local-compatibility-2} of Proposition \ref{proposition:local-compatibility} is satisfied. 
\end{proof}

\section{Local Incompatibility of Entropy Rates for Hidden Markov Models}

In this section, we present an example of a hidden Markov model (HMM)
such that the local compatibility is violated. 

Fix alphabets ${\cal X}=\{-1,1\}$ and ${\cal Y}=\{-1,1,\san{e}\}$.
For an edge measure $p \in {\cal M}_m$ on ${\cal X}^{m+1}$, let 
$\bm{X}_p = \{X_{p,t}\}_{t=0}^\infty$ be the Markov chain induced by the transition matrix $K_p$ and the stationary distribution.
Then, let $\bm{Y}_p = \{Y_{p,t} \}_{t=0}^\infty$ be the observation of $\bm{X}_p$ through
a memoryless binary erasure channel (BEC) with erasure probability $0<\varepsilon<1$, i.e., for each $t$, 
\begin{align} \label{eq:base-HMM}
Y_{p,t} = \left\{
\begin{array}{ll}
X_{p,t} & \mbox{with probability } 1 - \varepsilon \\
\san{e} & \mbox{with probability } \varepsilon
\end{array}
\right.
\end{align}

For the first-order HMM, i.e., $\bm{Y}_p$ is induced by some $p \in {\cal M}_1$,
the following expression of the entropy rate of $\bm{Y}_p$ follows from the mutual information rate formula in \cite{LiHan:18}.
\begin{proposition}[\cite{LiHan:18}] \label{proposition:HMM}
For the HMM given by \eqref{eq:base-HMM} for some $p \in {\cal M}_1$, the entropy rate is given by
\begin{align}
H(\bm{Y}_p) := \lim_{n\to\infty}\frac{1}{n} H(Y_{p,1}^n) = h(\varepsilon) + (1-\varepsilon)^2 \sum_{k=1}^\infty \varepsilon^{k-1} H(X_{p,k}|X_{p,0}).
\end{align}
\end{proposition}

For $p \in {\cal M}_m$, if we let 
\begin{align}
\mathscr{H}^\varepsilon_m(p) := H(\bm{Y}_p),
\end{align} 
then $\mathscr{H}_m^\varepsilon$ can be regarded as a function on ${\cal M}_m$;
obviously, $\mathscr{H}^\varepsilon_m$ is compatible with $\mathscr{H}^\varepsilon_r$ for $1 \le r < m$.

Fix an integer $m \ge 2$.
We will show that $\mathscr{H}^\varepsilon_m$ is not locally compatible with $\mathscr{H}^\varepsilon_1$
at $q_0 = \iota_{1\to m}(p_0)$ for the edge measure $p_0\in {\cal M}_1$ specified below.

Fix $0 < \rho < 1$. Let $p_0 \in {\cal M}_1$ be the edge measure given by
\begin{align} \label{eq:base-edge-measure}
p_0(x,x^\prime) = \frac{1+\rho xx^\prime}{4}.
\end{align}
Then, the corresponding transition matrix is 
\begin{align}
K_{p_0}(x^\prime |x) = \frac{1+\rho xx^\prime}{2}.
\end{align}
In this special case, the entropy rate in Proposition \ref{proposition:HMM} can be written as
\begin{align}
\mathscr{H}_1^\varepsilon(p_0) = h(\varepsilon) + (1-\varepsilon)^2 \sum_{k=1}^\infty \varepsilon^{k-1} h\bigg(\frac{1-\rho^k}{2}\bigg).
\end{align}

In order to show that $\mathscr{H}_m^\varepsilon$ is not locally compatible with $\mathscr{H}_1^\varepsilon$ at $q_0=\iota_{1\to m}(p_0)$,
let us consider a family of edge measures passing through $q_0$ as follows.
Let 
\begin{align} \label{eq:mu}
\mu(x_0^{m-1}) := \frac{1}{2} \prod_{j=1}^{m-1} K_{p_0}(x_j|x_{j-1}) = \frac{1}{2} \prod_{j=1}^{m-1} \frac{1+\rho x_{j-1}x_j}{2},
\end{align}
and, for $\theta \in \mathbb{R}$, let
\begin{align} \label{eq:definition-edge-measure-perturbed}
q_\theta(x_0^m) := \mu(x_0^{m-1}) \frac{1+\{ \rho x_{m-1} + \theta(x_0 - \rho x_1)\} x_m}{2}.
\end{align}
Since
\begin{align}
|\rho x_{m-1} + \theta (x_0 - \rho x_1)| \le \rho + |\theta| (1+\rho),
\end{align}
the edge measure in \eqref{eq:definition-edge-measure-perturbed} is well defined as long as
\begin{align} \label{eq:theta-region}
|\theta| < \frac{1-\rho}{1+\rho}.
\end{align}
By noting that $\mu(x_0^{m-1})$ is reversible, i.e., 
\begin{align}
\mu(x_0^{m-1}) = \frac{1}{2} \prod_{j=1}^{m-1} K_{p_0}(x_{j-1}|x_{j}),
\end{align}
and 
\begin{align}
\sum_{x_0} K_{p_0}(x_0|x_1) x_0 = \rho x_1,
\end{align}
we can verify that
\begin{align} \label{eq:m-marginal}
\sum_{x_0} q_\theta(x_0^m) = \mu(x_1^m),
\end{align}
i.e., $\mu$ is the stationary distribution of $K_{q_\theta}$ for any $\theta$ satisfying \eqref{eq:theta-region}. 
Thus, the transition matrix corresponding to $q_\theta$ is 
\begin{align} \label{eq:kernel-q-theta}
K_{q_\theta}(x_m|x_0^{m-1}) = \frac{1+\{ \rho x_{m-1} + \theta(x_0 - \rho x_1)\} x_m}{2}.
\end{align}
We can also verify that
\begin{align}
q_0 = \iota_{1\to m}(p_0)
\end{align}
at $\theta = 0$.

By \eqref{eq:m-marginal}, the distribution of every block of at most $m$ consecutive symbols is independent of $\theta$.
In particular, $\pi_{m\to r}(q_\theta) = \pi_{m\to r}(q_0)$ for every $1 \le r < m$.
In contrast, the joint distribution of the two endpoints $X_{q_\theta,0}$ and $X_{q_\theta,m}$ varies with $\theta$.

\begin{theorem} \label{theorem:incompatibility}
Let $p_0 \in {\cal M}_1$ be given by \eqref{eq:base-edge-measure}. For $m >1$, the edge measure $q_\theta \in {\cal M}_m$ 
given by \eqref{eq:definition-edge-measure-perturbed} satisfies
\begin{align}
\mathscr{H}_m^\varepsilon(q_\theta) = \mathscr{H}_m^\varepsilon(q_0) + A_m \theta + {\cal O}(\theta^2),~~~\theta \to 0,
\end{align}
where 
\begin{align} \label{eq:definition-A-m}
A_m := - \frac{(1-\varepsilon)^2(1-\rho^2)}{2} \sum_{k=m}^\infty (k-m+1)\varepsilon^{k-1} \rho^{k-m} \log \frac{1+\rho^k}{1-\rho^k}.
\end{align}
More specifically, for
\begin{align}
B_m := \frac{(1+\rho)^2 \varepsilon^m}{2(1-\varepsilon)} \log \frac{1+\rho^m}{1-\rho^m}
\end{align}
and $\theta$ satisfying \eqref{eq:theta-region}, we have
\begin{align} \label{eq:incompatibility-approximation}
| \mathscr{H}_m^\varepsilon(q_\theta) - \mathscr{H}_m^\varepsilon(q_0) - A_m \theta | \le \bigg(B_m + \frac{1}{\ln 2} \bigg) \theta^2.
\end{align}
\end{theorem}

From Theorem \ref{theorem:incompatibility}, we have the following corollary.
\begin{corollary} \label{corollary:incompatibility}
For $m > 1$, the entropy rate function $\mathscr{H}_m^\varepsilon$ is not locally compatible with $\mathscr{H}_1^\varepsilon$ at $q_0$.
\end{corollary}
\begin{proof}
Consider the family of edge measures $q_\theta$ given by \eqref{eq:definition-edge-measure-perturbed} with $\theta$ satisfying \eqref{eq:theta-region}.
Since $\pi_{m\to 1}(q_\theta)=p_0$, the compatibility of $\mathscr{H}_m^\varepsilon$ with $\mathscr{H}_1^\varepsilon$ implies
\begin{align}
\mathscr{H}_1^\varepsilon(\pi_{m\to 1}(q_\theta)) = \mathscr{H}_1^\varepsilon(p_0) = \mathscr{H}_m^\varepsilon(q_0).
\end{align}
It follows from Theorem \ref{theorem:incompatibility} that
\begin{align}
\mathscr{H}_m^\varepsilon(q_\theta) - \mathscr{H}_1^\varepsilon(\pi_{m\to 1}(q_\theta)) = A_m \theta + {\cal O}(\theta^2).
\end{align}
Since $0<\rho <1$ and $0<\varepsilon <1$, every summand in \eqref{eq:definition-A-m} is strictly positive, and hence $A_m < 0$.

On the other hand, using \eqref{eq:definition-edge-measure-perturbed} and the identity $|x_0-\rho x_1| = 1 - \rho x_0 x_1$, we obtain
\begin{align}
\| q_\theta - q_0 \|_1 &= |\theta| \sum_{x_0^{m-1}} \mu(x_0^{m-1}) |x_0 - \rho x_1 | \\
&= |\theta| \sum_{x_0,x_1} p_0(x_0,x_1) (1-\rho x_0 x_1) \\
&= (1-\rho^2) |\theta|.
\end{align}
Consequently, we have
\begin{align}
\lim_{\theta \to 0} \frac{| \mathscr{H}_m^\varepsilon(q_\theta) - \mathscr{H}_1^\varepsilon(\pi_{m\to 1}(q_\theta))|}{\| q_\theta - q_0\|_1} 
= \frac{|A_m|}{1-\rho^2} > 0.
\end{align}
Thus, the local compatibility condition \eqref{eq:local-compatibility} fails along the path $\theta \mapsto q_\theta$.
\end{proof}

The proof of Theorem \ref{theorem:incompatibility} is given in Sec.~\ref{subsection:proof-main} 
after establishing several lemmas in Secs.~\ref{subsection:prepare-1}-\ref{subsection:prepare-3}.

\subsection{Evaluation of correlation of hidden process} \label{subsection:prepare-1}

Recall that $\bm{X}_{q_\theta} = \{ X_{q_\theta,t}\}_{t=0}^\infty$ is the Markov chain induced by the 
transition matrix $K_{q_\theta}$ corresponding to the edge measure $q_\theta \in {\cal M}_m$ given by \eqref{eq:definition-edge-measure-perturbed}.
We can derive the following recursive formula for the correlation
\begin{align} \label{eq:correlation}
c_k(\theta) := \mathbb{E}[ X_{q_\theta,0} X_{q_\theta,k}].
\end{align}

\begin{lemma} \label{lemma:correlation}
The correlation \eqref{eq:correlation} is given by
\begin{align} \label{eq:c_k-less-m}
c_k(\theta) = \rho^k,~~~0 \le k < m,
\end{align}
and
\begin{align}  \label{eq:c_k-bigger-m}
c_k(\theta) = \rho c_{k-1}(\theta) + \theta \{ c_{k-m}(\theta) - \rho c_{k-m+1}(\theta)\},~~~ k \ge m.
\end{align}
Furthermore, the derivative\footnote{For each $k$, note that $c_k(\theta)$ is a polynomial of $\theta$,
and thus it is differentiable.}
$d_k := c_k^\prime(0)$ satisfies 
\begin{align} \label{eq:recursion-d-k}
d_k =  \rho d_{k-1} + (1-\rho^2)\rho^{k-m}
\end{align}
for $k \ge m$, and
\begin{align} 
d_k = \left\{
\begin{array}{ll}
0 & \mbox{if } 0 \le k < m \\
(k-m+1)(1-\rho^2)\rho^{k-m} & \mbox{if } k \ge m
\end{array}
\right. \label{eq:d_k}
\end{align}
\end{lemma}
\begin{proof}
Since $(X_{q_\theta,0},\ldots,X_{q_\theta,m-1})$ are distributed according to $\mu$ given by \eqref{eq:mu}, we have \eqref{eq:c_k-less-m}.
For $k \ge m$, since $\bm{X}_{q_\theta}$ is an $m$th-order Markov chain, \eqref{eq:kernel-q-theta} implies 
\begin{align}
\mathbb{E}[X_{q_\theta,k}| X_{q_\theta,0}^{k-1}] &= \mathbb{E}[X_{q_\theta,k}|X_{q_\theta,k-m}^{k-1}] \\
&= \rho X_{q_\theta,k-1} + \theta ( X_{q_\theta,k-m} - \rho X_{q_\theta,k-m+1}). \label{eq:conditional-expectation}
\end{align}
Thus, by multiplying both sides of \eqref{eq:conditional-expectation} by $X_{q_\theta,0}$ and by taking expectations, we have 
\eqref{eq:c_k-bigger-m}. By differentiating \eqref{eq:c_k-less-m} and \eqref{eq:c_k-bigger-m},  and by noting that $c_j(0)=\rho^j$,
we have $d_k = 0$ for $0\le k < m$ and
\begin{align}
d_k = \rho d_{k-1} + \{ \rho^{k-m} - \rho^{k-m+2}\} = \rho d_{k-1} + (1-\rho^2)\rho^{k-m}
\end{align}
for $k \ge m$, which is \eqref{eq:recursion-d-k}. 
By solving this recursive formula with $d_{m-1}=0$, we have \eqref{eq:d_k}.
\end{proof}

By noting $c_k(0)=\rho^k$ and $c_k^\prime(0)=d_k$, we have the following explicit bound on the Taylor approximation.
\begin{lemma} \label{lemma:taylor-approximation}
We have
\begin{align}
| c_k(\theta) - \rho^k - d_k \theta  | \le \frac{(k-m+1)(k-m)}{2} (1+\rho)^2 \theta^2,~~~k \ge m.
\end{align}
\end{lemma}
\begin{proof}
Let 
\begin{align}
\Delta_k(\theta) := c_k(\theta) - \rho^k
\end{align}
for $k\ge 0$. Since $c_k(\theta)=\rho^k$ for $1\le k <m$ by Lemma \ref{lemma:correlation} and $c_0(\theta)=1$, we have $\Delta_k(\theta)=0$
for $0\le k < m$. For $k \ge m$, by subtracting $\rho^k$ from both sides of \eqref{eq:c_k-bigger-m}, we obtain
\begin{align} \label{eq:recursion-Delta-k}
\Delta_k(\theta) = \rho \Delta_{k-1}(\theta) + \theta\{ c_{k-m}(\theta) - \rho c_{k-m+1}(\theta)\}.
\end{align}
Since $|c_j(\theta)| \le 1$ for every $j\ge 0$ and $0 < \rho < 1$, we obtain
\begin{align}
|\Delta_k(\theta)| \le |\Delta_{k-1}(\theta)| + (1+\rho)|\theta|.
\end{align}
Iterating this inequality from $\Delta_{m-1}(\theta)=0$, we obtain
\begin{align}
|\Delta_k(\theta)| \le (k-m+1)(1+\rho)|\theta|
\end{align}
for $k \ge m$. 

Next, let
\begin{align}
R_k(\theta) := \Delta_k(\theta) - d_k \theta.
\end{align}
By \eqref{eq:d_k}, $R_k(\theta)=0$ for $0 \le k < m$. Subtracting $\theta$ times \eqref{eq:recursion-d-k}
from the recursion for $\Delta_k(\theta)$ in \eqref{eq:recursion-Delta-k} gives
\begin{align}
R_k(\theta) = \rho R_{k-1}(\theta) + \theta\{  \Delta_{k-m}(\theta) - \rho \Delta_{k-m+1}(\theta) \}
\end{align}
for $k \ge m$. Since $m\ge 2$, both $k-m$ and $k-m+1$ lie between $0$ and $k-1$ for every $k \ge m$. Thus, for $k \ge m$, the preceding bound on $\Delta_j(\theta)$
and the fact that $\Delta_j(\theta)=0$ for $j < m$ imply
\begin{align}
\max_{0 \le j \le k-1} |\Delta_j(\theta)| \le (k-m) (1+\rho)|\theta|.
\end{align}
Consequently, 
\begin{align}
|R_k(\theta)| &\le \rho |R_{k-1}(\theta)| + (1+\rho)|\theta| \max_{0 \le j \le k-1} |\Delta_j(\theta)| \\
&\le |R_{k-1}(\theta)| + (k-m) (1+\rho)^2 \theta^2.
\end{align}
In particular, $R_m(\theta)=0$. Iterating the last inequality, we obtain
\begin{align}
|c_k(\theta) -\rho^k - d_k \theta| &= |R_k(\theta)| \\
&\le (1+\rho)^2 \theta^2 \sum_{j=m}^k (j-m) \\
&= \frac{(k-m+1)(k-m)}{2} (1+\rho)^2 \theta^2,
\end{align}
which completes the proof of the lemma.
\end{proof}

\subsection{Evaluation of cross-entropy}

Let 
\begin{align}
L_n(\theta) := \mathbb{E}\big[ - \log P_{Y_{q_0,1}^n}(Y_{q_\theta,1}^n)\big]
\end{align}
be the cross-entropy of the observed sequence of block length $n$. 
Let
\begin{align}
\ell_k(\theta) := \mathbb{E}\big[ - \log K_{p_0}^k(X_{q_\theta,k}|X_{q_\theta,0}) \big].
\end{align}
Here, $K_{p_0}^k$ denotes the $k$-step transition matrix of the first-order Markov chain induced by $p_0$.
The quantity $\ell_k(\theta)$ is the expected logarithmic loss incurred by predicting $X_{q_\theta,k}$ from $X_{q_\theta,0}$
using this reference transition matrix.
By using the identity $\bol{1}[x_0 = x_k] = \frac{1+x_0 x_k}{2}$ and 
by using the notation of the correlation between $X_{q_\theta,0}$ and $X_{q_\theta,k}$
introduced in \eqref{eq:correlation}, we have
\begin{align}
\Pr\big( X_{q_\theta,0} = X_{q_\theta,k} \big) = \frac{1+c_k(\theta)}{2}.
\end{align}
Thus, by noting
\begin{align}
K_{p_0}^k(x_k|x_0) = \frac{1+\rho^k x_0 x_k}{2},
\end{align}
we have
\begin{align} \label{eq:ell-c_k}
\ell_k(\theta) = - \frac{1+c_k(\theta)}{2} \log \frac{1+\rho^k}{2} - \frac{1-c_k(\theta)}{2}\log \frac{1-\rho^k}{2}.
\end{align}

We derive an explicit expression of $L_n(\theta)$ in terms of $\ell_k(\theta)$.
\begin{lemma} \label{lemma:evaluation-cross-entropy}
For $n\ge 1$, we have
\begin{align} \label{eq:evaluation-C_n}
L_n(\theta) = n h(\varepsilon) + (1-\varepsilon^n) + (1-\varepsilon)^2 \sum_{k=1}^{n-1} (n-k) \varepsilon^{k-1} \ell_k(\theta)
\end{align}
and 
\begin{align} \label{eq:limit-C_n}
L(\theta) := \lim_{n\to\infty} \frac{1}{n} L_n(\theta) = h(\varepsilon) + (1-\varepsilon)^2 \sum_{k=1}^\infty \varepsilon^{k-1} \ell_k(\theta).
\end{align}
\end{lemma}
\begin{proof}
Let $U_i = \bol{1}[ Y_{q_\theta,i} \neq \san{e}]$. The variables $U_1,\ldots,U_n$ are i.i.d. $\rom{Ber}(1-\varepsilon)$ and independent of $X_{q_\theta,1}^n$.
Let 
\begin{align}
R := \sum_{i=1}^n U_i
\end{align}
be the number of non-erasure bits, and let $1 \le \tau_1 < \cdots < \tau_R \le n$ be non-erased indices among $U_1^n$.

Note that (i) erasures occur independently of $X_{q_\theta,1}^n$;
(ii) the first non-erased bit $Y_{q_\theta,\tau_1}$ is distributed equally on $\{-1,1\}$;
(iii) conditioned on non-erased events, the distributions of $(Y_{q_\theta,\tau_1},\ldots, Y_{q_\theta,\tau_R})$
and $(X_{q_\theta,\tau_1},\ldots,X_{q_\theta,\tau_R})$ are the same. 
Here, the key observation is that the reference process $\bm{X}_{q_0}$ is a first-order Markov chain,
even though the perturbed process $\bm{X}_{q_\theta}$ need not be. Consequently, conditioned on
a given erasure pattern, the likelihood under the reference distribution factorizes into the initial distribution
and the multi-step transition probabilities between consecutive non-erased positions.
Thus, we can write
\begin{align} \label{eq:decomposition-erasure-hidden-process}
- \log P_{Y_{q_0,1}^n}(Y_{q_\theta,1}^n) = - \log P_{U_1^n}(U_1^n) + \bol{1}[ R \ge 1] - \sum_{j=2}^R \log K_{p_0}^{\tau_j-\tau_{j-1}}(X_{q_\theta,\tau_j}|X_{q_\theta,\tau_{j-1}})
\end{align}
where the summation $\sum_{j=2}^R$ is understood as $0$ if $R=0$ or $1$.

Note that
\begin{align}
\mathbb{E}[ -\log P_{U_1^n}(U_1^n)] &= n h(\varepsilon), \label{eq:entropy-of-erasure} \\
\mathbb{E}[ \bol{1}[R \ge 1]] &= 1- \varepsilon^n. \label{eq:one-erasure-event}
\end{align}
For $1 \le k < n$ and $1 \le i \le n-k$, let 
\begin{align}
J_{i,k} := \bol{1}[ U_i = U_{i+k}=1,~U_{i+1}=\cdots = U_{i+k-1}=0],
\end{align}
which represents whether $(i,i+k)$ are consecutive non-erased positions or not.
Then, the number of distance-$k$ consecutive non-erased positions is
\begin{align}
N_k = \sum_{i=1}^{n-k} J_{i,k}.
\end{align} 
Since 
\begin{align}
\Pr( J_{i,k} = 1 ) = (1-\varepsilon)^2 \varepsilon^{k-1},
\end{align}
we have
\begin{align}
\mathbb{E}[ N_k] = \sum_{i=1}^{n-k} \mathbb{E}[J_{i,k}] = (n-k) (1-\varepsilon)^2 \varepsilon^{k-1}.
\end{align}
By the stationarity of $\bm{X}_{q_\theta}$
and  the independence of the erasure pattern from $\bm{X}_{q_\theta}$, we have
\begin{align}
\mathbb{E}\bigg[
- \sum_{j=2}^R \log K_{p_0}^{\tau_j-\tau_{j-1}}(X_{q_\theta,\tau_j}|X_{q_\theta,\tau_{j-1}})
\bigg]
&= \mathbb{E}\bigg[ \sum_{k=1}^{n-1} N_k \ell_k(\theta) \bigg] \\
&= \sum_{k=1}^{n-1} (n-k)(1-\varepsilon)^2 \varepsilon^{k-1} \ell_k(\theta). \label{eq:evaluation-last-term}
\end{align}
Thus, by combining \eqref{eq:decomposition-erasure-hidden-process}, \eqref{eq:entropy-of-erasure},
\eqref{eq:one-erasure-event}, and \eqref{eq:evaluation-last-term}, we have \eqref{eq:evaluation-C_n}.

After dividing \eqref{eq:evaluation-C_n} by $n$, extend the sum to all $k \ge 1$ by replacing
$(n-k)/n$ with $\max[1-k/n,0]$. Since
\begin{align} 
0 \le \ell_k(\theta) \le  \log \frac{2}{1-\rho},
\end{align}
the resulting summands are bounded by $\varepsilon^{k-1} \log\frac{2}{1-\rho}$, which is summable.
Thus, \eqref{eq:limit-C_n} follows by the dominated convergence theorem.
\end{proof}

\subsection{Approximation of Entropy by Cross-entropy} \label{subsection:prepare-3}

Now, we approximate the entropy rate $\mathscr{H}_m^\varepsilon(q_\theta)=H(\bm{Y}_{q_\theta})$ by the cross-entropy rate $L(\theta)$ introduced in \eqref{eq:limit-C_n}.
\begin{lemma} \label{lemma:approximation-entropy-croas-entropy}
For $\theta$ satisfying \eqref{eq:theta-region}, we have
\begin{align} \label{eq:approximation-entropy-cross}
0 \le L(\theta) - \mathscr{H}_m^\varepsilon(q_\theta) \le \frac{\theta^2}{\ln 2}.
\end{align} 
\end{lemma}
\begin{proof}
For each $n\ge 1$, we have
\begin{align} \label{eq:approximation-entropy-cross-proof-1}
L_n(\theta) - H(Y_{q_\theta,1}^n) = D(P_{Y_{q_\theta,1}^n} \| P_{Y_{q_0,1}^n}).
\end{align}
Since $Y_{q_\theta,1}^n$ is the observation of $X_{q_\theta,1}^n$ via erasure channels, the data processing
inequality implies
\begin{align} \label{eq:approximation-entropy-cross-proof-2}
D(P_{Y_{q_\theta,1}^n} \| P_{Y_{q_0,1}^n}) \le D(P_{X_{q_\theta,1}^n} \| P_{X_{q_0,1}^n}).
\end{align}
Since $X_{q_\theta,1}^m$ and $X_{q_0,1}^m$ have the common distribution $\mu$, if $n > m$, 
repeated applications of chain rules provide 
\begin{align} \label{eq:approximation-entropy-cross-proof-3}
D(P_{X_{q_\theta,1}^n} \| P_{X_{q_0,1}^n}) = (n-m) \mathbb{E}\big[ D(K_{q_\theta}(\cdot | X_{q_\theta,1}^m) \| K_{q_0}(\cdot | X_{q_\theta,1}^m)) \big];
\end{align}
if $n \le m$, then the divergence is $0$.

In the rest of the proof, we upper bound \eqref{eq:approximation-entropy-cross-proof-3} by using the
chi-square divergence. For fixed $x_1^m \in {\cal X}^m$, we can evaluate the chi-square divergence as
\begin{align}
\chi^2(K_{q_\theta}(\cdot | x_1^m) \| K_{q_0}(\cdot | x_1^m))
&= \sum_{x_{m+1}\in \{-1,1\}} \frac{(K_{q_\theta}(x_{m+1}|x_1^m) - K_{q_0}(x_{m+1}|x_1^m))^2}{K_{q_0}(x_{m+1}|x_1^m)} \\
&= \sum_{x_{m+1}\in \{-1,1\}} \frac{(\theta (x_1 - \rho x_2)x_{m+1}/2)^2}{(1+\rho x_m x_{m+1})/2} \\
&= \frac{\theta^2 (x_1 - \rho x_2)^2}{1-\rho^2}.
\end{align}
By using the relation between the KL-divergence and the chi-square divergence 
\begin{align} 
D(K_{q_\theta}(\cdot | x_1^m) \| K_{q_0}(\cdot | x_1^m)) \le \frac{1}{\ln 2} \chi^2(K_{q_\theta}(\cdot | x_1^m) \| K_{q_0}(\cdot | x_1^m))
\end{align}
and by noting
\begin{align}
\mathbb{E}_\mu[(X_1 - \rho X_2)^2] = 1 + \rho^2 - 2 \rho \mathbb{E}_\mu[X_1 X_2] = 1 - \rho^2,
\end{align}
we have
\begin{align} \label{eq:approximation-entropy-cross-proof-4}
\mathbb{E}\big[ D(K_{q_\theta}(\cdot | X_{q_\theta,1}^m) \| K_{q_0}(\cdot | X_{q_\theta,1}^m)) \big] \le \frac{\theta^2}{\ln 2}.
\end{align}
Thus, by combining \eqref{eq:approximation-entropy-cross-proof-1}, \eqref{eq:approximation-entropy-cross-proof-2}, \eqref{eq:approximation-entropy-cross-proof-3},
and \eqref{eq:approximation-entropy-cross-proof-4}, and by taking the limit after dividing by $n$, we have \eqref{eq:approximation-entropy-cross}.
\end{proof}

\subsection{Proof of Theorem \ref{theorem:incompatibility}} \label{subsection:proof-main}

Since the cross-entropy rate $L(\theta)$ coincides with the entropy rate $\mathscr{H}_m^\varepsilon(q_0)$ at $\theta=0$, 
Lemma \ref{lemma:approximation-entropy-croas-entropy}
implies
\begin{align}
| \mathscr{H}_m^\varepsilon(q_\theta) - \mathscr{H}_m^\varepsilon(q_0) - A_m \theta |
&= | L(\theta) - L(0) - A_m \theta + \mathscr{H}_m^\varepsilon(q_\theta) - L(\theta) | \\
&\le | L(\theta) - L(0) - A_m \theta | + | \mathscr{H}_m^\varepsilon(q_\theta) - L(\theta) | \\
&\le | L(\theta) - L(0) - A_m \theta | + \frac{\theta^2}{\ln 2}. \label{eq:theorem-main-proof-0}
\end{align}

Denote 
\begin{align}
\Lambda_k := \log \frac{1+\rho^k}{1-\rho^k}.
\end{align}
By noting that $c_k(0) = \rho^k$, we have (cf.~\eqref{eq:ell-c_k})
\begin{align} \label{eq:theorem-main-proof-1}
\ell_k(\theta) - \ell_k(0) = - \frac{\Lambda_k}{2} ( c_k(\theta) - \rho^k).
\end{align}
Since $c_k(\theta) = \rho^k$ for $1\le k < m$ by Lemma \ref{lemma:correlation}, we have
$\ell_k(\theta) - \ell_k(0)=0$ for $1\le k < m$.
Thus, Lemma \ref{lemma:evaluation-cross-entropy}
and \eqref{eq:theorem-main-proof-1} imply
\begin{align}
L(\theta) - L(0) &= (1-\varepsilon)^2 \sum_{k=1}^\infty \varepsilon^{k-1}( \ell_k(\theta) - \ell_k(0)) \\
&= - \frac{(1-\varepsilon)^2}{2} \sum_{k=m}^\infty \varepsilon^{k-1} \Lambda_k (c_k(\theta) - \rho^k) \\
&= - \frac{(1-\varepsilon)^2}{2} \sum_{k=m}^\infty \varepsilon^{k-1} \Lambda_k d_k \theta 
- \frac{(1-\varepsilon)^2}{2} \sum_{k=m}^\infty \varepsilon^{k-1} \Lambda_k (c_k(\theta) - \rho^k - d_k \theta ) \label{eq:theorem-main-proof-2}
\end{align}
By substituting the expression of $d_k$ in \eqref{eq:d_k} of Lemma \ref{lemma:correlation} into the first term of \eqref{eq:theorem-main-proof-2}, 
we obtain $A_m \theta$. Thus, by using Lemma \ref{lemma:taylor-approximation}, we have
\begin{align}
| L(\theta) - L(0) - A_m \theta | &\le \frac{(1-\varepsilon)^2}{2} \sum_{k=m}^\infty \varepsilon^{k-1} \Lambda_k | c_k(\theta) - \rho^k - d_k \theta | \\
&\le \frac{(1-\varepsilon)^2(1+\rho)^2}{4} \theta^2 \sum_{k=m}^\infty \varepsilon^{k-1} (k-m+1)(k-m) \Lambda_k \\
&\le \frac{(1-\varepsilon)^2(1+\rho)^2}{4} \theta^2 \Lambda_m \sum_{k=m}^\infty \varepsilon^{k-1} (k-m+1)(k-m), \label{eq:theorem-main-proof-3}
\end{align}
where the last inequality follows from $\Lambda_k \le \Lambda_m$ for $k \ge m$. By substituting 
\begin{align}
\sum_{k=m}^\infty \varepsilon^{k-1} (k-m+1)(k-m) = \frac{2\varepsilon^m}{(1-\varepsilon)^3}
\end{align} 
into \eqref{eq:theorem-main-proof-3}, we have
\begin{align} \label{eq:theorem-main-proof-4}
| L(\theta) - L(0) - A_m \theta | \le B_m \theta^2. 
\end{align}

Consequently, by combining \eqref{eq:theorem-main-proof-0} and \eqref{eq:theorem-main-proof-4}, we have \eqref{eq:incompatibility-approximation}.
\qed

\section{Discussion} \label{section:discussion}

As we have mentioned in Sec.~\ref{section:introduction}, this paper is motivated by the question of what we mean by a single-letter characterization. Even though the pursuit of single-letter characterizations has become an established research paradigm in information theory,  
a single-letter characterization has not been found so far for many problems in network information theory. 
Although it is unclear how widely this view is shared, the author is inclined to believe that 
a single-letter characterization in the conventional sense may not exist for some of those problems.
For instance, for the binary modulo-sum problem, multi-letter Ahlswede–Han coding played a crucial role in the recent derivation 
of a necessary condition for the optimality of the Slepian–Wolf region \cite{TsuWat:26}. 
It seems rather difficult to find a single-letter characterization from which we can derive this result.\footnote{At the FFCS workshop in February 2026, the author highlighted the potential importance of multi-letter coding in the context of distributed function computation \cite[Sec.~3.50]{DeppeEtAl26}.}
However, at this point, it is not clear to the author how to formulate this belief as a well-defined mathematical problem.\footnote{Recently, a preprint appeared establishing the uncomputability of capacity regions for a variety of problems in network information theory \cite{Uncomputable26}. 
Although the binary modulo-sum problem was not addressed therein, it is conceivable that its minimum achievable sum rate is also uncomputable as a function of the source distribution, thereby precluding any single-letter characterization that would imply computability.}

The notion of local compatibility introduced in this paper is a rather strong requirement; thus, it may not be appropriate to discuss characterizations of the fundamental limits of coding problems for i.i.d. sources in terms of this property. 
On the other hand, embedding into extended models seems natural; if there were a general method for characterizing the fundamental limit of a coding problem, 
it is natural to expect that the same method would yield a characterization not only for the original source but also for sources in the extended model.
Thus, the basic idea of this paper, i.e., ruling out certain characterizations by investigating the behavior of the quantity of interest 
in a neighborhood of a given source after embedding it into an extended model,
may help us better understand why compact and tractable characterizations are difficult to obtain for certain coding problems.

\section*{Use of AI}

The author used OpenAI’s ChatGPT (GPT-5 and GPT-6 series) throughout the development and writing of this paper. 
The question motivating this work, namely, what we mean by a single-letter characterization, arose from the author’s previous research on network information theory. 
The ideas of embedding into higher-order models and local compatibility were inspired by the author’s experience in information geometry and second-order asymptotic analysis and were refined with the help of AI. Motivated by his earlier work on Markov sources, the author chose the entropy rate of HMMs as a subject for investigating local compatibility.
AI proposed the source construction in Theorem \ref{theorem:incompatibility} and provided a proof of the failure of local compatibility. The author reconstructed the proof and wrote the version presented in this manuscript. The views expressed in Sec.~\ref{section:discussion} are those of the author. The author takes full responsibility for the entire content of this paper.

\section*{Acknowledgment}

This work was supported in part by JSPS KAKENHI Grant Numbers JP26K02864 and JP26H02489, and by JST, CRONOS, Japan Grant Number JPMJCS25N5.


\bibliographystyle{../../../09-04-17-bibtex/IEEEtranS}
\bibliography{../../../09-04-17-bibtex/reference}

\end{document}